\newcommand{\CLASSINPUTinnersidemargin}{54pt}
\newcommand{\CLASSINPUTtoptextmargin}{54pt}

\documentclass[letterpaper, 10 pt, conference]{styles/ieee/IEEEconf}

\IEEEoverridecommandlockouts

\makeatletter
\def\IEEEtitletopspaceextra{0.25in}
\makeatother

\usepackage{styles/cns_style_original}
\usepackage{styles/cns_variables_template}
\usepackage{styles/cns_eqf_variables}
\usepackage{styles/cns_bins_variables}
\usepackage{styles/cns_derivation_variables}
\usepackage{styles/cns_range_slam_variables}

\renewcommand{\equref}[1]{~(\ref{equ:#1})}

\DeclareMathOperator{\col}{col}

\usepackage{pbalance}
\usepackage{enumitem}

\usepackage[caption=false]{subfig}

\usepackage{algorithm}
\usepackage{algpseudocode}

\makeatletter
\newcommand{\algmargin}{\the\ALG@thistlm}
\makeatother
\algnewcommand{\LongState}[1]{%
  \State\parbox[t]{\dimexpr\linewidth-\algmargin\relax}{%
    \hangindent=\algorithmicindent\hangafter=1
    \strut #1\strut}}

\newcommand{\chol}{\operatorname{chol}}

\usepackage{booktabs}

\begin{document}

\title{Combining Adequate Symmetry Choices with Unscented Equivariant Filtering}
\author{%
    Martin Scheiber$^{1}$, Yixiao Ge$^{2}$, Giulio Delama$^{1}$, Stephan Weiss$^{1}$, and Robert Mahony$^{2}$%
    \thanks{This work has received funding from the Christian Doppler Gesellschaft - Transfer.Science2Spinoff (Project AIONIC),
        by the FFG project SAMURAI (FO999913968), funded by the Austrian Federal Ministry for Climate Action, Environment, Energy, Mobility, Innovation, and Technology (BMK),
        and was partially sponsored by the Army Research Office and was partially accomplished under Cooperative Agreement Number W911NF-21-2-0245.
        The views and conclusions contained in this document are those of the authors and should not be interpreted as representing the official policies, either expressed or implied, of the Army Research Office or the U.S. Government. The U.S. Government is authorized to reproduce and distribute reprints for Government purposes notwithstanding any copyright notation herein.
    }%
    \thanks{$^{1}$ These authors are with the Institute of Smart Systems Technologies, Control of Networked Systems Group, University of Klagenfurt, Klagenfurt, Austria. Email: {\tt\scriptsize \{firstname.lastname\}@ieee.org}}%
    \thanks{$^{2}$ These authors are with the System Theory and Robotics Lab, Australian National University, Canberra, Australia. Email: {\tt\scriptsize \{firstname.lastname\}@anu.edu.au}}%
    \thanks{{\textbf{Pre-print version, accepted Jul/2026 for CDC 2026, DOI follows ASAP~\copyright IEEE.}}}%
}

\maketitle

\begin{abstract}
    The performance of an extended Kalman filter depends critically on the choice of coordinates in which the filter is implemented.
    A poor choice of coordinates leads to linearisation error that gets ``baked into'' the covariance estimate and degrades filter performance.
    Equivariant filters (EqF) find ``good'' coordinates by exploiting symmetry compatible with the system dynamics (minimising prediction linearisation error), or the measurement equation (minimising measurement update linearisation error), or both.
    When it is not possible to choose a single symmetry that is compatible with both the system dynamics and the measurement equation, it is of interest to ask which symmetry should be prioritised to maximise performance.
    In this paper, we show that for a typical filtering problem, with a good system model and noisy measurements, then the symmetry should be chosen to prioritise the measurement geometry.
    In this case, the prediction step of the filter becomes non-linear and we propose an Unscented Equivariant Filter (UEqF), based on a generalisation of the Lie-Group UKF (LG-UKF) proposed in \cite{brossard_unscented_2017} to homogeneous state spaces, to improve the filter performance.
    We showcase this approach empirically on an example problem, estimating the position of a 3D point with Euclidean velocity kinematics using polar range measurements.
    Choosing the standard Euclidean symmetry, one recovers linear prediction dynamics with a nonlinear measurement, while using the spherical symmetry, one has a linear measurement update equation with nonlinear prediction dynamics.
    The proposed UEqF with spherical symmetry outperforms the standard EKF, the EqF with either Euclidean or spherical symmetry, and the LG-UKF.
\end{abstract}

\section{Introduction \& Related Work}
\label{sec:intro}

Recent advances in filter-based estimation have highlighted the role of group symmetry in localisation problems for robotics.
In particular, the use of Lie groups and Lie algebras has led to filters that respect the geometric structure of the state space.
The \ac{eqf}~\cite{vangoor_equivariant_2020, vangoor_equivariant_2023} methodology abstracts the nonlinear system dynamics of a filter problem from a state space on a manifold onto a symmetry group and formulates the filter equations and error dynamics using Lie group structures.
This abstraction generates many advantages, including smaller linearisation errors, improved convergence behaviour, and leads to more consistent filters~\cite{vangoor_equivariant_2023, fornasier_equivariant_2025}.

\begin{figure}[t]
    \centering
    \subfloat[Gaussian Distribution in $\RGN{3}$ \label{fig:eye_catcher_1}]{\includegraphics[width=\linewidth]{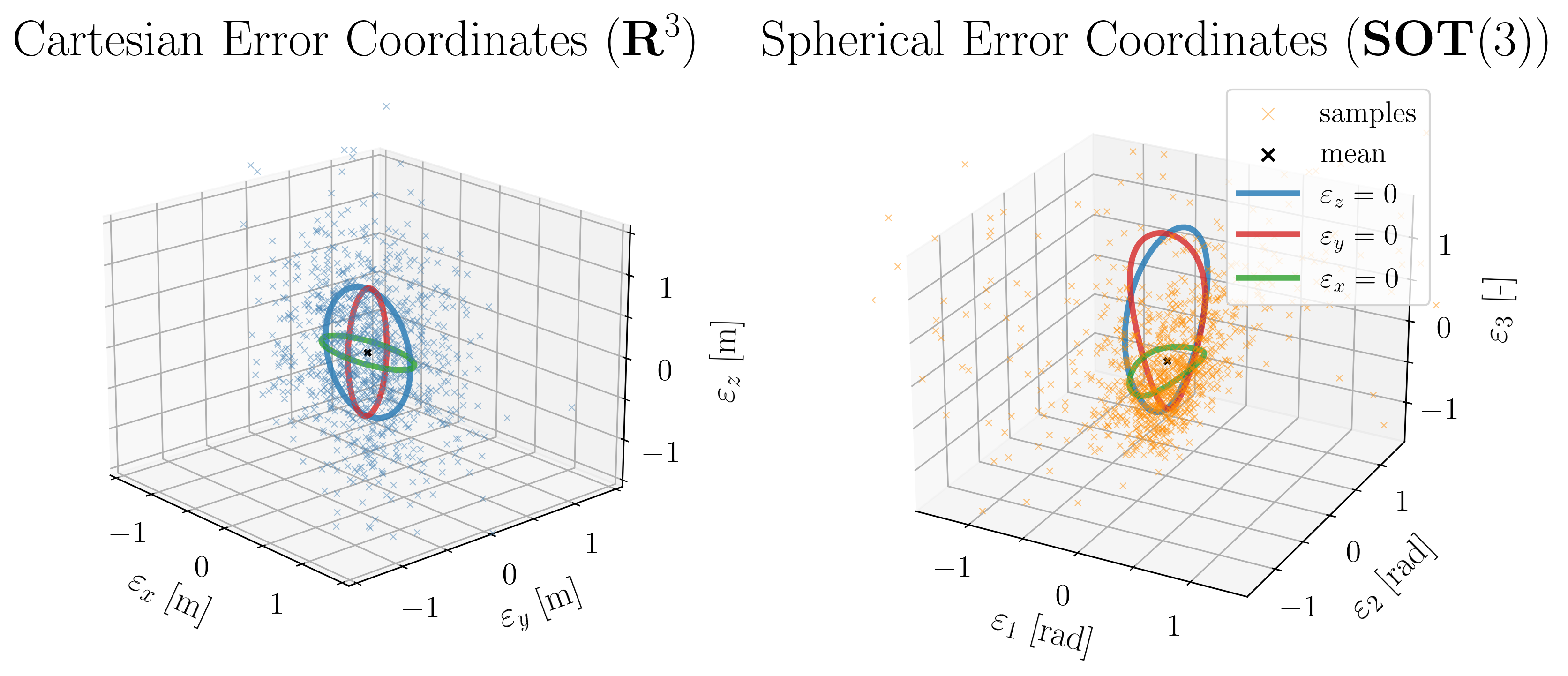}}\\
    \subfloat[Gaussian Distribution in $\SOT{3}$ \label{fig:eye_catcher_2}]{\includegraphics[width=\linewidth]{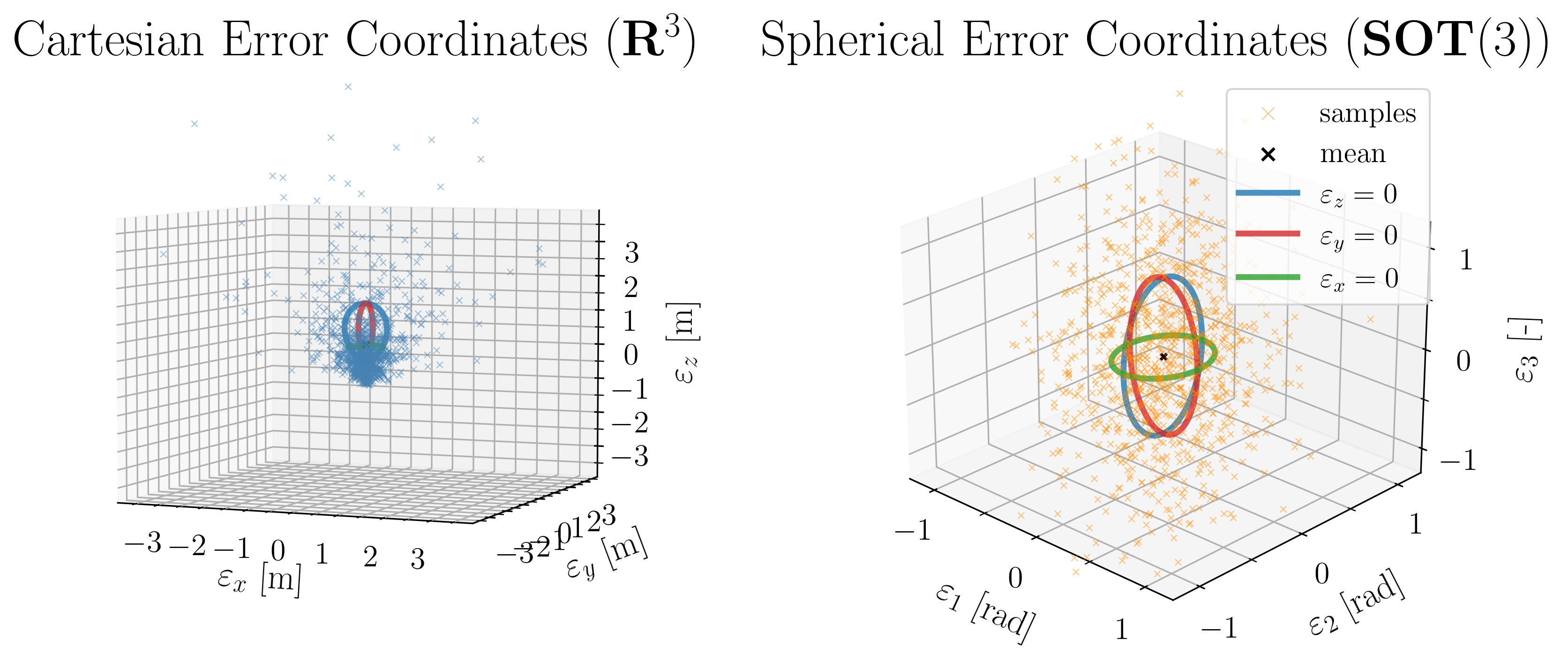}}
    \caption{Influence of the choice of symmetry or coordinates on the error distributions. When tracking a position with Euclidean input, the input noise is Gaussian distributed in the Euclidean space ($\RGN{3}$ symmetry), while creating a distorted distribution in spherical coordinates ($\SOT{3}$) (a). Similarly, in (b), the range measurement's noise can yield a Gaussian distribution in the spherical $\SOT{3}$ symmetry while resulting in a distortion in Euclidean space. In this work, we therefore argue that symmetry and error coordinates should be chosen to align the Gaussian distribution with the filter linearisation error, depending on the fusion method and noise magnitude, for either the propagation or the update.}
    \label{fig:eye_catcher}
\end{figure}

Different symmetries can be chosen for the same estimation problem.
Several works have analysed the estimation performance of various Lie groups in inertial navigation systems~\cite{fornasier_equivariant_2025, fornasier_equivariant_2024a}.
The question of whether left- or right-symmetries are better for a given problem has been investigated
\cite{barrau_geometry_2023, ge_difference_2026, han_arxiv_cteskf_2025} and resolved recently~\cite{ge_difference_2026, maurer_arxiv_equivalence_2025}.
Taking the noise distribution possibilities in~\figref{eye_catcher} as an example, there are two separate equivariance conditions that are important in choosing a symmetry for a problem.
A symmetry may be chosen to be compatible with the system dynamics; for example, the system dynamics are left- or right-invariant, or group-affine~\cite{barrau_invariant_2018}, or fundamental~\cite{vangoor_equivariant_2020}.
In this case, the error system linearisation in the symmetry-induced coordinates is almost global \cite{barrau_invariant_2018}. That is, the linearisation is not exact, but the same linearisation holds on the range of definition of the Lie-group exponential function~\figref{eye_catcher_1}.
Or a symmetry may be chosen to be compatible with the output equation; for example, the output is equivariant or linear in the symmetry representation.
In this case, it is possible to compute a better linearisation of the output \cite{vangoor_equivariant_2023, vangoor_eqvio_2023} by exploiting symmetry, as is the case for the equivariant range-only SLAM~\cite{ge_equivariant_2025}. One can even write the output as a linear function of the symmetry-induced coordinates~\figref{eye_catcher_2}, which is common for measurement functions which are non-linear in Cartesian coordinates (e.g., UWB range).
In certain special cases, both the system dynamics and the measurement equation are compatible with a given symmetry, and the performance of the filter benefits significantly. Biased inertial navigation systems INS fusing position measurements are a prime example for such systems~\cite{fornasier_equivariant_2025, fornasier_equivariant_2024a, barrau_geometry_2023}.
In other cases, the symmetry must be adapted either to the measurement, e.g. equivariant visual inertial odometry (EqVIO)~\cite{vangoor_eqvio_2023}, or to the system, such as invariant SLAM applications~\cite{brossard_exploiting_2019}. Indeed, there are problems where there is no known symmetry compatible with either system dynamics or measurement.

In this paper, we analyse the role of symmetry in contributing to the performance of a filter.
In order to provide a clear differentiation between prioritising system dynamics or measurement geometry, we deliberately choose the most simple physically motivated system we can imagine with different symmetries for measurement and propagation. 
The example problem we consider is 3D-point kinematics with range measurements. 
That is, we consider the kinematics 
\begin{IEEEeqnarray}{rCl}
    \dot{p} &=& v + \eta, \qquad \eta \sim \euN(\zye[3][1], \vQ).
\label{eq:system}
\end{IEEEeqnarray}
for known input $v \in \R^3$, along with a measurement model 
\begin{IEEEeqnarray}{rCl}
    y &=& \lvert p\rvert + \upsilon, \qquad \upsilon \sim \euN(0, \sigma). 
    \label{eq:measurement}
\end{IEEEeqnarray}
In Euclidean coordinates $p \in \R^3$, the system dynamics are linear, while the output is non-linear.
In spherical coordinates, $(\theta, \phi, r)$, the system dynamics are non-linear, while the measurement $y = r$ is linear.
We study these two cases through the lens of equivariant filtering, using the additive Euclidean symmetry $\textbf{R}^3$ for Euclidean coordinates for the dynamics, and the Scaled Orthogonal symmetry $\SOT{3}$~\cite{vangoor_arxiv_eqvio_2022} that leads to spherical coordinates, for the measurement. 
\

We simulate the \ac{eqf} in both coordinates and oberve that the performance of the \ac{eqf} using the $\SOT{3}$ spherical coordinates outperforms the \ac{eqf} in the Cartesian coordinates, noting that the \ac{eqf} in the Cartesian coordinates
--- essentially a classical \ac{ekf}.
We go on to ask whether it is possible to do better than this when the symmetry cannot be chosen compatible with both system dynamics and update.
The \ac{ukf}~\cite{julier_unscented_2004, wan_unscented_2000, wan_unscented_2001} provides a computationally feasible methodology that is tailored to dealing with non-linearities in filtering.
Moreover, the \ac{ukf} methodology is well-suited to compensating for non-linear system dynamics in the filter's propagation step, thereby additionally improving the fusion process in the update step.

We propose the Unscented Equivariant Filter (UEqF) that uses the \ac{ukf} methodology on the lifted system for the propagation step of the filter, and then uses standard Bayesian fusion in coordinates adapted from a symmetry, where the measurement equation is equivariant for the update.
The resulting algorithm is demonstrably superior to the EqF derived in either symmetry and the LG-UKF, which is only defined in the Euclidean coordinates.

\section{Problem Setup}
\label{sec:motivation}

Analysis in \acp{ins} has focused on finding the best symmetry for the core (biased)-\ac{ins} systems states and error dynamics~\cite{fornasier_equivariant_2025}.
However, especially when the noise levels are magnitudes higher in the update sensors compared to the system model quality, one could argue that symmetries prioritising the system output are of higher relevance. With this section, we outline the impact of the different design choices.

\subsection{Coordinate Choice}

To emphasise the impact of the choice of symmetry and state representation, we chose to analyse the following example problem: We want to estimate a robot's 3D position using 3D velocity inputs and 1D range measurements. The two intuitive options for the state representation are using either Cartesian or spherical coordinates.

\subsubsection{Cartesian Coordinates}
Let $\xi := \vp \in \mangrp \equiv \R[3]$ be the manifold state and $u := \vv \in \inpgrp \equiv \R[3]$ the input, then the noise free problem can be formulated as
\begin{IEEEeqnarray}{rCl}
    f(\xi, u) &=& \dot{\vp} = \vv, \\
    h(\xi) &=& \norm{\vp} =: y,
\end{IEEEeqnarray}
where $y \in \outgrp \equiv \R_+$ is the output. This choice of state representation has the advantage that the dynamics are linear. However, the non-linear measurement can yield erroneous updates due to linearisations in filter-based approaches.

\subsubsection{Spherical Coordinates}
The same problem can be formulated in a manifold using spherical coordinates, with the tuple $\xi := \group{\theta, \phi, r} \in \Sph^1 \times \Sph^1 \times \R_+$ while keeping the input $\vv$, where $\theta$ is the polar angle, $\phi$ the azimuth angle, and $r$ the radial distance.\footnote{According to ISO 80000-2:2019 ``physics convention''.~\cite{iso_800002_2019}} 
The noise free model is given by 
\begin{IEEEeqnarray}{rCl}
    \group{
            \begin{matrix}
                \dot{r} \\ \dot{\theta} \\ \dot{\phi}
    \end{matrix}} 
    &=& 
    \group{
        \begin{matrix}
            \sin(\theta)\cos(\phi)v_x + \cos(\theta)\sin(\phi)v_y + \cos(\phi)v_z \\
            \frac{\cos(\theta)\cos(\phi)v_x + \cos(\theta)\sin(\phi)v_y - \sin(\theta)v_z}{r}\\
            \frac{-\sin(\phi)v_x +\cos(\phi)v_y}{r\sin(\theta)}
    \end{matrix}} \quad \label{equ:dynamics_spherical} \\
    h(\xi) &=& r =: y
\end{IEEEeqnarray}
In this representation, the advantages are the opposite of those of Cartesian coordinates, with a linear update while the dynamics are non-linear.

\subsection{Symmetry Groups}
\label{sec:sym_groups}

In \acp{eqf}, these state representations can be abstracted using symmetry groups. This shift allows a coherent definition of the state manifold, while introducing local error coordinates corresponding to the symmetry Lie group via its Lie algebra.

Thus, let $\xi := \vp \in \mangrp \equiv \R[3]$ be the common state on the manifold and $u := \vv \in \inpgrp \equiv \R[3]$ be the common input. One then requires right group actions, $\gaction \AtoB{\symgrp \times \mangrp}{\mangrp}$ and $\iaction \AtoB{\symgrp \times \inpgrp}{\inpgrp}$ to link the symmetry group with the manifold and input space. Additionally, in \acp{eqf} the local error coordinates $\varepsilon$ are defined using the normal coordinates of the symmetry group error, i.e.
\begin{IEEEeqnarray}{rCl}
    \varepsilon := \vartheta(e_{\vp}) = \log_{\symgrp} \Big( \groupactionPI[][\mathring{\xi}]{e_{\vp}} \Big)\V \in \R[m] \label{equ:local_coords}
\end{IEEEeqnarray}
with $e_{\vp} \in \mangrp$ and $m = \dim(\mangrp) = 3$. $\mathring{\xi}$ is the origin on the manifold and $\gactionPI[][\mathring{\xi}] \AtoB{\mangrp}{\symgrp}$ the inverse of the group action with the implicit parameter $\mathring{\xi}$.

The following section uses Lie groups and Lie algebras. To map between the vector space $\R[m]$ and a symmetry group and its tangent space, the following maps are used
\begin{IEEEeqnarray*}{rCl}
    (\cdot)\W: \R[m] \rightarrow \tgsymgrp &\qquad& (\cdot)\V: \tgsymgrp \rightarrow \R[m], \\
    \exp_{\tgsymgrp}: \tgsymgrp \rightarrow \symgrp &\qquad& \log_{\tgsymgrp}: \symgrp \rightarrow \tgsymgrp .
\end{IEEEeqnarray*}
We also use the combined notation, e.g. $\log_{\tgsymgrp}\V: \symgrp \rightarrow \R[m]$.

\subsubsection{\texorpdfstring{$\RGN{3}$}{R³} Symmetry Group}
\label{sec:r3_sym_grp}

The symmetry group $\RGN{3} \equiv \R[3]$ is a matrix Lie group by itself, with equivalent Lie algebra, i.e. $\rgn{3} \equiv \R[3]$. Thus, let $p_X \in \RGN{3} := \symgrp$ be a symmetry group element, with its inverse $p_X^{-1} = -p_X $ and identity $\id = 0$. Further, its matrix representation is given by
\begin{IEEEeqnarray}{rCl}
    X &:=&
    \begin{bmatrix}
        \eye[3] & p_X \\
        \zye[1][3] & 1
    \end{bmatrix} \in \RGN{3} \subset \R[4][4] \IEEEnonumber \,.
\end{IEEEeqnarray}

One can then derive the following group and input actions:
\begin{IEEEeqnarray}{rCl}
    \groupaction[\RGN{}][]{X, \xi} &:=& \vp + p_X, \IEEEyesnumber \\%
    \inputaction[\RGN{}]{X, u} &:=& \vv. \IEEEyesnumber
\end{IEEEeqnarray}
Additionally, to lift the dynamics onto the symmetry group, a \emph{lift} $\lft \AtoB{\mangrp \times \inpgrp}{\tgsymgrp}$ is required
\begin{IEEEeqnarray}{rCl}
    \lift[\RGN{}]{\xi, u} := \vv .
\end{IEEEeqnarray}

Using \equref{local_coords}, the local error coordinates for the $\RGN{3}$-symmetry group are,
\begin{IEEEeqnarray}{rCl}
    \err[\RGN{}] &=& {}^{\RGN{}}\vartheta(e_{\vp}) =  \log_{\rgn{3}}\V \Big( e_{\vp} - \mathring{\vp} \Big) .
\end{IEEEeqnarray}

\subsubsection{\texorpdfstring{$\SOT{3}$}{SOT(3)} Symmetry Group}
\label{sec:sot3_sym_grp}

Let $Y := (R_Y, q_Y) = Q_Y \in \SOT{3} := \symgrp$ be a symmetry group state, with $Q_Y\I = (R_Y\T, q_Y\I)$ and $\id = (\eye[3][3], 1)$. A valid matrix representation is given by
\begin{IEEEeqnarray}{rCl}
    Y &:=&
    \begin{bmatrix}
        R_Y & \zye[3][1] \\
        \zye[1][3] & q_Y
    \end{bmatrix} \in \SOT{3} \subset \R[4][4] \,. \IEEEnonumber
\end{IEEEeqnarray}

There is no unique parametrisation for the required group actions. Therefore, we choose to follow the inverse parametrisation for the actions as was done in previous work~\cite{ge_equivariant_2025}
\begin{IEEEeqnarray}{rCl}
    \groupaction[\SOT{}]{X, \xi} &:=& \frac{1}{q_Y} R_Y\T \vp, \\
    \inputaction[\SOT{}]{X, u} &:=& \frac{1}{q_Y} R_Y\T \vv.
\end{IEEEeqnarray}
For the $\SOT{3}$-symmetry the lift partially incorporates the non-linearity of~\eqref{equ:dynamics_spherical}, and derives to
\begin{IEEEeqnarray}{rCl}
    \lift[\SOT{}]{\xi, u} :=
    \begin{cases}
        \lft[\SOT{}][R_Y] &:= \smin \frac{\vp\W \vv}{\norm{\vp}^2}, \\
        \lft[\SOT{}][q_Y] &:= \smin \frac{\vp\T \vv}{\norm{\vp}^2} .
    \end{cases}
\end{IEEEeqnarray}

Due to the overparametrisation of the $\SOT{3}$-group with group dimension $\dim{\symgrp} = 4$, the local coordinates must be additionally constrained. We follow recent work~\cite{ge_equivariant_2025,vangoor_eqvio_2023}, which constrains the origin on the manifold to be the unit vector in z, i.e. $\mathring{\xi} = \mathring{\vp} = \bmat{0,&0,&1}\T = \ez$. Using this constraint, we select the local coordinates
\begin{IEEEeqnarray}{rCl}
    \err[\SOT{}] &=& {}^{\SOT{}}\vartheta(e_{\vp}) = \bmat{
        \arccos\left(\tfrac{e_{3}}{\norm{e_{\vp}}}\right) \tfrac{e_{2}}{\norm{\ezW e_{\vp}}} \\
        \arccos\left(\tfrac{e_{3}}{\norm{e_{\vp}}}\right) \tfrac{- e_{1}}{\norm{\ezW e_{\vp}}} \\
        \smin \log(\norm{e_{\vp}})
    },
\end{IEEEeqnarray}
where $e_{\vp} = \bmat{e_{1}, & e_{2}, & e_{3}}\T$, which can be derived using \eqref{equ:local_coords}.

The $\SOT{3}$ symmetry also provides an equivariant output action $\cfgout\AtoB{\symgrp \times \outgrp}{\outgrp}$ with
\begin{IEEEeqnarray}{rCl}
    \confoutput[\SOT{}]{X, y} &=& \measfx{\groupaction[\SOT{}]{X, \xi}} := q_{Y}\I y
\end{IEEEeqnarray}
Several works have shown that systems with equivariant output actions significantly reduce the linearisation error ($\hot{\varepsilon^3}$) in the update step~\cite{vangoor_equivariant_2023,fornasier_equivariant_2025}, compared to first-order error in other \ac{ekf} realisations.

These two symmetry groups allow us to then design two distinct \acp{eqf}. However, they still suffer from the drawbacks of either highly non-linear dynamics, represented in the lift, or highly non-linear, non-equivariant measurements. Furthermore, all \ac{ekf}-based approaches do linearise the error dynamics and, in doing so, limit the noise characteristics to the second-order stochastics, i.e., a Gaussian distribution. This limitation remains in the \ac{eqf} designs using either symmetry group. Therefore, for such a non-linear problem, we propose to use unscented transforms to better account for non-Gaussian noise characteristics.

\section{Unscented Equivariant Filter}
\label{sec:ukf_symmetry}

The choice of state coordinates can greatly influence the associated noise distribution. In our example problem, the input noise is Gaussian distributed in Cartesian space, whereas the measurement is Gaussian-distributed in range (or spherical space). Hence, even an abstraction onto a symmetry using equivariant theory can suffer from a non-Gaussian distribution in either the dynamics or measurements. Therefore, we propose using the unscented transform to improve the filter's uncertainty estimation up to the second-order stochastics.

In equivariant theory, the state error $\varepsilon$ and covariance $\covmat$ lie in the local coordinate space $\R[m]$, linked to the random variable $\xi \in \mangrp$ with its distribution $\xi \sim \euN_{\mstate<est>} (\err<avg>, \covmat)$ through the local coordinate chart $\vartheta(e)$. This abstraction decouples the symmetry and error state spaces from the manifold state and allows us to define the problem using different symmetry groups to track the same $\xi \in \mangrp$. For notation simplicity, we will use the $X \in \RGN{3}$ elements and $\RGN{3}$ actions in the following section.

The distinct group actions and elements allow the definition of concentrated Gaussians~\cite{ge_arxiv_geometry_2025}
\begin{IEEEeqnarray}{rCl}
    \xi \sim p(\xi) &=& \alpha \exp \biggl\{ -\dfrac{1}{2} \Big| \errorfx[][\hat{\xi}]{\xi} - \err<avg> \Big|^{2}_{\covmatI} \biggr\},
\end{IEEEeqnarray}
where $\alpha$ is a normalisation factor, and using the equalities $e = \groupaction[\RGN{}]{\hat{X}\I, \xi}$ and $\hat{X} = \groupactionPI[][\mathring{\xi}]{\hat{\xi}}$, and
\begin{IEEEeqnarray}{rCl}
    \errorfx[][\hat{\xi}]{\xi} &=& \log_{\rgn{3}}\V \big( \groupactionPI[\RGN{}][\mathring{\xi}]{ \groupaction{\hat{X}\I, \xi} } \big) \IEEEnonumber \\%
    &=& \log_{\rgn{3}}\V \big( \groupactionPI[\RGN{}][\mathring{\xi}]{e} \big) = {}^{\RGN{}}\vartheta(e) . \IEEEyesnumber
\end{IEEEeqnarray}
We further use the equivalent random variable definition on the symmetry group,
\begin{IEEEeqnarray}{rCl}
    \hat{X} &:=& \exp_{\tgsymgrp}({}^{\RGN{}}\varepsilon\W) \bar{X}, \label{equ:rv_sym_grp}
\end{IEEEeqnarray}
where $\bar{\xi} = \groupaction{\bar{X}, \mathring{\xi}}$. 

These definitions allow us to derive an \emph{unscented equivariant filter} (UEqF), which generalises the algorithm presented in~\cite{brossard_unscented_2017} using equivariant group theory. We further refine this filtering method by linking the manifold to a symmetry group and local coordinates, enabling unscented estimation for homogeneous symmetries.

\subsection{Propagation}

The model for the homogeneous system is in the form
\begin{IEEEeqnarray}{rCl}
    \dot{X} &=& X \lift{\xi, u + \eta}, \label{equ:sym_grp_dynamics}
\end{IEEEeqnarray}
where $\eta \in \inpgrp \subset \R[l]$ is the input noise, with $\eta \sim \euN(\zye[l][1], \vQ)$.
The propagation of the mean is straightforward,
\begin{IEEEeqnarray}{rCl}
    \bar{X}_{k+1|k} &=& \bar{X}_{k|k} \exp_{\symgrp} \bigg( \lift{\bar{\xi}_{k|k}, u_{k}} \delt \bigg) \label{equ:ukf_prop_mean}
\end{IEEEeqnarray}
which, according to \cite{brossard_unscented_2017}, is valid up to second order of the error $\varepsilon$ for Lie groups. Note that $\bar{\xi}_{k|k} = \groupaction[][\mathring{\xi}]{\bar{X}_{k|k}}$.

To propagate the covariance, the change of the error coordinates between two consecutive time steps by applying the random variable definition of~\equref{rv_sym_grp} in the group dynamics~\equref{sym_grp_dynamics} is thus given by
\begin{IEEEeqnarray}{rCl}
    \exp_{\tgsymgrp} (\errW[][k+1|k]) \gstate<avg>[][k+1|k] &=&
    \exp_{\tgsymgrp} (\errW[][k|k]) \gstate<avg>[][k+1|k] \cdot \IEEEnonumber\\
    &&\quad \exp_{\tgsymgrp}(\lift[]{\mstate<avg>[][k|k], \sysin[k] + \noisein[k]} \delt) \qquad \IEEEnonumber\\
    \exp_{\tgsymgrp} (\errW[][k+1|k])  &=&
    \exp_{\tgsymgrp} (\errW[][k|k]) \gstate<avg>[][k|k] \cdot \IEEEnonumber\\
    &&\quad (\lift[]{\mstate<avg>[][k|k], \sysin[k] + \noisein[k]} \delt)  \gstateI<avg>[][k+1|k] \IEEEnonumber\\
    \err[][k+1|k] &=&
    \log_{\tgsymgrp}\V \Big( \exp_{\tgsymgrp} (\errW[][k|k]) \gstate<avg>[][k|k] \cdot \IEEEnonumber\\
    &&\quad (\lift[]{\mstate<avg>[][k|k], \sysin[k] + \noisein[k]} \delt)  \gstateI<avg>[][k+1|k] \Big)\qquad \IEEEyesnumber \label{equ:ueqf_prop_err_mean}
\end{IEEEeqnarray}

Then, specific points $\va_{j}$, called Sigma points, are drawn from the combined covariance and process noise matrices $\covmat[][\text{aug}] = \diag(\covmat[][k|k], \vQ) \in \R[(m+l)][(m+l)]$ (c.f. Algorithm~\ref{alg:sigma_points}). These Sigma points are then used in \eqref{equ:ueqf_prop_err_mean} to calculate the propagated covariance $\covmat[][k+1|k]$ and error mean $\err<avg>[][k+1|k]$ is calculated, as outlined in Algorithm~\ref{alg:ueqf_propagation}.

\begin{algorithm}[t]
    \caption{Sigma-Point Selection}
    \label{alg:sigma_points}
    \footnotesize
    \begin{algorithmic}[1]
        \Function{SigmaPoints}{$\bar{\va},\ \covmat$}
            \Statex \textbf{input:} mean $\bar{\va} \in \R[d][1]$, covariance $\covmat \in \R[d][d]$
            \Statex \textbf{output:} points $\{\va_j\}_{j=0}^{2d}$, weights $\{W_a^j, W_c^j\}_{j=0}^{2d}$
            \State $\lambda \gets (\alpha^2 - 1)\,d$
            \State $\vL \gets \chol \big((d + \lambda)\,\covmat\big)$
                \Comment{$\vL\vL\T = (d+\lambda)\covmat$}
            \State $\va_0 \gets \bar{\va}$
            \State $W_a^0 \gets \tfrac{\lambda}{d + \lambda}$,
                   \quad
                   $W_c^0 \gets \tfrac{\lambda}{d + \lambda} + (1 - \alpha^2 + \beta)$
            \For{$j = 1, \dots, d$}
                \State $\va_{j}   \gets \bar{\va} + \col(\vL)_j$
                \State $\va_{j+d} \gets \bar{\va} - \col(\vL)_j$
                \State $W_a^j = W_c^j \gets \tfrac{1}{2(d + \lambda)}$
            \EndFor
            \State \Return $\{\va_j\}_{j=0}^{2d}$, $\{W_a^j, W_c^j\}_{j=0}^{2d}$
        \EndFunction
    \end{algorithmic}
\end{algorithm}
\begin{algorithm}[t]
    \caption{UEqF Propagation Step}
    \label{alg:ueqf_propagation}
    \footnotesize
    \begin{algorithmic}[1]
        \Function{Propagate}{$\gstate<avg>[][k|k],\ \err<avg>[][k|k],\ \covmat[][k|k],\ \sysin[k],\ \delt$}
            \Statex \textbf{input:} prior state $\gstate<avg>[][k|k] \in \symgrp$,
                    error mean $\err<avg>[][k|k] \in \R[m][1]$,
                    covariance $\covmat[][k|k] \in \R[m][m]$,
                    input measurement $\sysin[k]$,
                    interval $\delt = t_{k+1} - t_k$
            \Statex \textbf{output:} predicted state $\gstate<avg>[][k+1|k]$,
                    error mean $\err<avg>[][k+1|k]$,
                    covariance $\covmat[][k+1|k]$
            \Statex \hrulefill
            \Statex \textit{Sigma points of the joint error-noise distribution}
            \State $d \gets m + l$
            \State $\covmat[][\mathrm{aug}] \gets \diag\big(\covmat[][k|k],\, \vQ\big) \in \R[d][d]$
            \State $\bar{\va} \gets \bmat{\errT<avg>[][k|k], & \bar{\eta}\T}\T \in \R[d][1]$
            \State $\{\va_j\}, \{W_a^j, W_c^j\} \gets
                    \Call{SigmaPoints}{\bar{\va},\, \covmat[][\mathrm{aug}]}$
                    \Comment{Alg.~\ref{alg:sigma_points}}
            \State $\va_j =: \bmat{\errT[][j], & \noiseinT[j]}\T$ with
                   $\err[][j] \in \R[m][1]$, $\noisein[j] \in \R[l][1]$
            \Statex \hrulefill
            \Statex \textit{Mean propagation}
            \State $\gstate<avg>[][k+1|k] \gets \gstate<avg>[][k|k]\,
                    \exp_{\symgrp}\!\bigg(
                        \lift{\groupaction[][\mstate<0>]{\gstate<avg>[][k|k]},\, \sysin[k]}\,\delt
                    \bigg)$
                \Comment{\eqref{equ:ukf_prop_mean}}
            \Statex \hrulefill
            \Statex \textit{Error propagation}
            \For{$j = 0, \dots, 2d$}
                \State $\errsym[][j] \gets {\exp_{\tgsymgrp}(\errW[][j])
                        \gstate<avg>[][k|k]
                        \big(\lifts[]{\mstate<avg>[][k|k],\sysin[k] + \noisein[j]}\,\delt\big)
                        \gstateI<avg>[][k+1|k]}$
                \State $\errpost[][j] \gets \log_{\tgsymgrp}\!\V\! \big( \errsym[][j] \big)$
                    \Comment{\eqref{equ:ueqf_prop_err_mean}}
            \EndFor
            \State $\err<avg>[][k+1|k] \gets \sum_{j=0}^{2d} W_a^j\, \errpost[][j]$
            \State $\covmat[][k+1|k] \gets \sum_{j=0}^{2d} W_c^j\,
                    \big(\errpost[][j] - \err<avg>[][k+1|k]\big)
                    \big(\errpost[][j] - \err<avg>[][k+1|k]\big)\T$
            \State \Return $\gstate<avg>[][k+1|k],\ \err<avg>[][k+1|k],\ \covmat[][k+1|k]$
        \EndFunction
    \end{algorithmic}
\end{algorithm}

\subsection{Update}

We consider the generic measurement
\begin{IEEEeqnarray}{rCl}
    y &=& h(\xi) + \upsilon \label{equ:meas_fx}
\end{IEEEeqnarray}
where $\upsilon \in \outgrp \subset \R[n], \upsilon \sim \euN(\bar{\nu}, \vR)$ is the measurement noise.

Similar to~\cite{brossard_unscented_2017}, we try to estimate the posterior $P(\varepsilon | y)$ for the local error coordinates $\varepsilon$ using Sigma points and the measurement function~\eqref{equ:meas_fx}. The relationship between the error and measurement is
\begin{IEEEeqnarray}{rCl}
    y &=& h(\groupaction[][\mathring{\xi}]{\hat{X}}) + \upsilon \IEEEnonumber\\
    &=& h(\groupaction[][\mathring{\xi}]{\exp_{\tgsymgrp}(\varepsilon) \bar{X}}) + \upsilon \IEEEyesnumber \label{equ:ueqf_meas_fx}
\end{IEEEeqnarray}

We then use drawn Sigma points, $\va_{j}\T = \bmat{\varepsilon_{j}\T, & \upsilon_{j}\T}$ to compute the measurement mean $\bar{y}$ and the measurement covariance $\covmat[][yy]$ and cross-covariance $\covmat[][ay]$, to approximate the innovation $\Delta$ and covariance posterior with
\begin{IEEEeqnarray}{rCl}
    \begin{bmatrix}
        \Delta \\ \star
    \end{bmatrix} &=& \bar{\va} + \covmat[][ay] \covmatI[][yy] (y - \bar{y}), \label{equ:ueqf_innovation} \\
    \bmat{\vGa & \star \\ \star & \star} &=& \covmat[][ay](\covmat[][ay] \covmatI[][yy])\T, \label{equ:ueqf_covupdate_gain} \\
    \covmat[][k+1|k+1] &=& \covmat[][k+1|k] - \vGa, \label{equ:ueqf_covupdate}
\end{IEEEeqnarray}
where $\vGa \in \R[m][m]$. The state is then updated using \eqref{equ:rv_sym_grp}, i.e.
\begin{IEEEeqnarray}{rCl}
    \bar{X}_{k+1|k+1} &=& \exp_{\tgsymgrp}(\Delta) \bar{X}_{k+1|k}
\end{IEEEeqnarray}
The full update algorithm is outlined in Algorithm~\ref{alg:ueqf_update}, where $0 < \alpha \leq 1$ and $\beta$ are chosen by the practitioner or through advanced algorithms~\cite{dunik_unscented_2012}.

\begin{algorithm}[t]
    \caption{UEqF Update Step}
    \label{alg:ueqf_update}
    \footnotesize
    \begin{algorithmic}[1]
        \Function{Update}{$\gstate<avg>[][k+1|k],\ \err<avg>[][k+1|k],\ \covmat[][k+1|k],\ \sysout[k+1]$}
            \Statex \textbf{input:} predicted state $\gstate<avg>[][k+1|k] \in \symgrp$,
                    error mean $\err<avg>[][k+1|k] \in \R[m][1]$,
                    covariance $\covmat[][k+1|k] \in \R[m][m]$,
                    output measurement $\sysout[k+1] \in \R[n][1]$
            \Statex \textbf{output:} posterior state $\gstate<avg>[][k+1|k+1]$,
                    error mean $\err<avg>[][k+1|k+1]$,
                    covariance $\covmat[][k+1|k+1]$
            \Statex \hrulefill
            \Statex \textit{Sigma points of the joint error-noise distribution}
            \State $q \gets m + n$
            \State $\covmat[][\mathrm{aug}] \gets \diag\big(\covmat[][k+1|k],\, \vR\big) \in \R[q][q]$
            \State $\bar{\va} \gets \bmat{\errT<avg>[][k+1|k], & \bar{\upsilon}\T}\T \in \R[q][1]$
            \State $\{\va_j\}, \{W_a^j, W_c^j\} \gets
                    \Call{SigmaPoints}{\bar{\va},\, \covmat[][\mathrm{aug}]}$
                    \Comment{Alg.~\ref{alg:sigma_points}}
            \State $\va_j =: \bmat{\errT[][j], & \upsilon_j\T}\T$ with
                   $\err[][j] \in \R[m][1]$, $\upsilon_j \in \R[n][1]$
            \Statex \hrulefill
            \Statex \textit{Output prediction}
            \For{$j = 0, \dots, 2q$}
                \State $\sysout[j] \gets
                        \measfx{\groupaction[][\mstate<0>]{
                            \exp_{\tgsymgrp}(\err[][j])\,\gstate<avg>[][k+1|k]}} + \upsilon_j$
                    \Comment{\eqref{equ:ueqf_meas_fx}}
            \EndFor
            \State $\bar{\sysout} \gets \sum_{j=0}^{2q} W_a^j\, \sysout[j]$
            \State $\covmat[][\sysout\sysout] \gets \sum_{j=0}^{2q} W_c^j\,
                    \big(\sysout[j] - \bar{\sysout}\big)
                    \big(\sysout[j] - \bar{\sysout}\big)\T \in \R[n][n]$
            \State $\covmat[][\va\sysout] \gets \sum_{j=0}^{2q} W_c^j\,
                    \big(\va_j - \bar{\va}\big)
                    \big(\sysout[j] - \bar{\sysout}\big)\T \in \R[q][n]$
            \Statex \hrulefill
            \Statex \textit{Correction}
            \State $\vK \gets \covmat[][\va\sysout]\,\covmatI[][\sysout\sysout] \in \R[q][n]$
            \State $\Delta \gets \vPi\Big(\bar{\va} + \vK\big(\sysout[k+1] - \bar{\sysout}\big)\Big)
                    \in \R[m][1]$
                \Comment{\eqref{equ:ueqf_innovation}}
            \State $\gstate<avg>[][k+1|k+1] \gets \exp_{\symgrp}(\Delta)\,\gstate<avg>[][k+1|k]$
                \Comment{\eqref{equ:rv_sym_grp}}
            \State $\covmat[][k+1|k+1] \gets \covmat[][k+1|k]
                    - \vPi\,\vK\,\covmat[][\sysout\sysout]\,\vK\T\,\vPi\T$
                \Comment{(\ref{equ:ueqf_covupdate_gain}-\ref{equ:ueqf_covupdate})}
            \State $\err<avg>[][k+1|k+1] \gets \mathbf{0}_{m \times 1}$
                \Comment{error reset}
            \State \Return $\gstate<avg>[][k+1|k+1],\ \err<avg>[][k+1|k+1],\ \covmat[][k+1|k+1]$
        \EndFunction 
    \end{algorithmic}
    \vspace{-1mm}
    \hrulefill \\
    \footnotesize{$\vPi \coloneqq \bmat{\eye[m] \  \zye[m][n]}$ is a helper matrix to perform extraction of \eqref{equ:ueqf_innovation} and \eqref{equ:ueqf_covupdate_gain}.}
\end{algorithm}

The difference between this UEqF algorithm and the LG-UKF in~\cite{brossard_unscented_2017} is that the problem is formulated on the symmetry group using error coordinates in $\R^{m}$ that link to the manifold state element $\xi \in \mangrp$, specifically through the group action in \eqref{equ:ueqf_meas_fx} and lift in \eqref{equ:ukf_prop_mean}. This abstraction, introduced by the equivariant filter theory~\cite{vangoor_equivariant_2023}, allows the usage of homogeneous coordinates, such as $\SOT{3}$, where the group dimension exceeds the manifold dimension. Yet, through the specific choice of origin $\mathring{\xi}$, its local error coordinate chart ${}^{\SOT{}}\vartheta(e_{\vp})$ can be derived, which allows the usage of Algorithm~\ref{alg:ueqf}.

\begin{remark}
Consider a different generative noise model for the range 
\[
y = |p|\cdot \exp(\upsilon), \qquad  \upsilon \sim \cN(1, \sigma). 
\]
This (multiplicative noise) model is common when the variance of the measurement scales with the distance of the point observed. 
In this case, the update step becomes true Gaussian fusion in the polar coordinates and 
Algorithm~\ref{alg:ueqf_update} could be replaced by the standard update equations. 
Since the noise model \eqref{equ:meas_fx} is not actually linear in the exponential coordinates of the group we have chosen to use the UEqF update. 
\end{remark}

\begin{algorithm}[t]
    \caption{Unscented Equivariant Filter (UEqF)}
    \label{alg:ueqf}
    \footnotesize
    \begin{algorithmic}[1]
        \Require Origin $\mstate<0> \in \cM$; initial estimate $\mstate[][0]$ and
                 covariance $\covmat[][0] \in \R[m][m]$;
                 noise means $\bar{\eta} \in \R[l][1]$, $\bar{\upsilon} \in \R[n][1]$ and
                 covariances $\vQ \in \R[l][l]$, $\vR \in \R[n][n]$;
                 scaling parameters $\alpha, \beta$ for Sigma points (Alg.~\ref{alg:sigma_points})
        \Ensure State estimate
                $\mstate<est>[][k] = \groupaction[][\mstate<0>]{\gstate<est>[][k]}$
                and covariance $\covmat<est>[][k]$ at every $t_k$
        \Statex \hrulefill
        \Statex \textbf{Initialisation}
        \State $\gstate<est>[][0|0] \gets \groupactionPI[][\mstate<0>]{\mstate[][0]}$,
               \quad $\err<avg>[][0|0] \gets \mathbf{0}_{m \times 1}$,
               \quad $\covmat<est>[][0|0] \gets \covmat[][0]$
        \Statex \hrulefill
        \Statex \textbf{Recursion}
        \For{$k = 0, 1, 2, \dots$}
            \State receive input measurement $\sysin[k]$ at time $t_k$
            \LongState{%
                $\big(\gstate<est>[][k+1|k],\, \err<avg>[][k+1|k],\, \covmat<est>[][k+1|k]\big)$\\
                $\gets \Call{Propagate}{\gstate<est>[][k|k],\, \err<avg>[][k|k],\,
                    \covmat<est>[][k|k],\, \sysin[k],\, t_{k+1} - t_k}$%
                \Comment{Alg.~\ref{alg:ueqf_propagation}}}
            \If{an output measurement $\sysout[k+1]$ is available}
                \LongState{ $\big(\gstate<est>[][k+1|k+1],\, \err<avg>[][k+1|k+1],\, \covmat<est>[][k+1|k+1]\big) \\
                        \gets \Call{Update}{\gstate<est>[][k+1|k],\, \err<avg>[][k+1|k],\,
                        \covmat<est>[][k+1|k],\, \sysout[k+1]}$
                    \Comment{Alg.~\ref{alg:ueqf_update}}}
            \Else
                \LongState {$\big(\gstate<est>[][k+1|k+1],\, \err<avg>[][k+1|k+1],\, \covmat<est>[][k+1|k+1]\big) \\
                        \gets \big(\gstate<est>[][k+1|k],\, \err<avg>[][k+1|k],\, \covmat<est>[][k+1|k]\big)$}
            \EndIf
            \State \textbf{output} $\mstate<est>[][k+1] =
                    \groupaction[][\mstate<0>]{\gstate<est>[][k+1|k+1]}$,
                    $\covmat<est>[][k+1] = \covmat<est>[][k+1|k+1]$
        \EndFor
    \end{algorithmic}
\end{algorithm}
\section{Evaluation}
\label{sec:evaluation}

To analyse the impact of the choice of symmetry and filter type, we simulate a sinusoidal trajectory with
\begin{IEEEeqnarray}{rCl}
    \vp(t) &=& \vp(0) +
    \begin{bmatrix}
        r \cos(\omega_{r} t) \\
        r \sin(\omega_{r} t) \\
        h \sin(\omega_{w} t)
    \end{bmatrix}
\end{IEEEeqnarray}
where $r = 2 \si{\meter}$, $h = 1 \si{\meter}$, $\omega_{r} = 2\pi$, and $\omega_{h} = 4\pi$. This analytic definition for the trajectory allows an exact derivation for the input $u$ and measurement $y$, which we select to generate at $f_{u} = \SI{200}{\hertz}$ and $f_{y} = \SI{20}{\hertz}$, respectively. To amplify the transient phase of the filters, we further initialise the initial estimate with an initial error of $e_{\vp} = \bmat{\smin 5,& 5,& 10}\T\si{\meter}$ and thus $\xi_{0} = \vp + e_{\vp}$. $\vp(0)$ is set to $\bmat{1,& \smin1,& 2}\T\si{\meter}$.

For the given problem, the $\RGN{3}$-EqF and an $\R[3]$-EKF are equivalent, and the $\RGN{3}$-UEqF results in the same algorithm as the LG-UKF from~\cite{brossard_unscented_2017}. Thus, for the following evaluation, we label them EqF and UEqF based on the Euclidean $\RGN{3}$ symmetry, and compare them with their realisations under the spherical $\SOT{3}$ symmetry for different noise realisations.
For a fair comparison, we compare $N = 100$ evaluations for each realisation of the input $\eta$ and measurement $\upsilon$ noise and present the averaged results. For the comparisons we evaluate the \emph{absolute position error (APE)} and \emph{normalized estimation error squared (NEES)} at every update step, with
\begin{IEEEeqnarray}{rCl c rCl}
    \text{APE} &=& \norm{\hat{\vp} - \vp}, &\qquad& \text{NEES} &=& \frac{1}{3} \varepsilon\T \covmatI<est> \varepsilon .
\end{IEEEeqnarray}
To compare the data, we further calculate the \emph{average APE (AAPE)} over all trajectories for each point in time. Additionally, we compute the individual \emph{average NEES (ANEES)} for three points in time ${t_i = \{10, 50, 90\}\,\si{\second}}$ for a window of $\pm\SI{5}{\second}$ to not present singular spikes. Outliers, as indicated by the ANEES boxplots with rings, are removed from the average APE calculations.

For a fair comparison, all filters need to be initialised similarly. However, due to the different covariance representations and initial error, no direct transform for the covariance matrix can be inferred. We select the initial covariances with
\begin{IEEEeqnarray}{rCl c rCl}
    \covmat[\RGN{}][0] &=& \bmat{4& 0& 0 \\ 0& 4& 0\\ 0& 0 &6}, &\qquad& \covmat[\SOT{}][0] &=& \bmat{1& 0& 0 \\ 0& 1& 0\\ 0& 0 &7} .
\end{IEEEeqnarray}
Both UEqFs have additional parameters, which are set to $\alpha=10^{\smin3}$ and $\beta=2$ based on~\cite{wan_unscented_2000} and tested empirically.

\begin{figure}[t]
    \centering
    \subfloat[Average Absolute Position Error \label{fig:eval_meas_noise_m2_ape}]{\includegraphics[width=\linewidth]{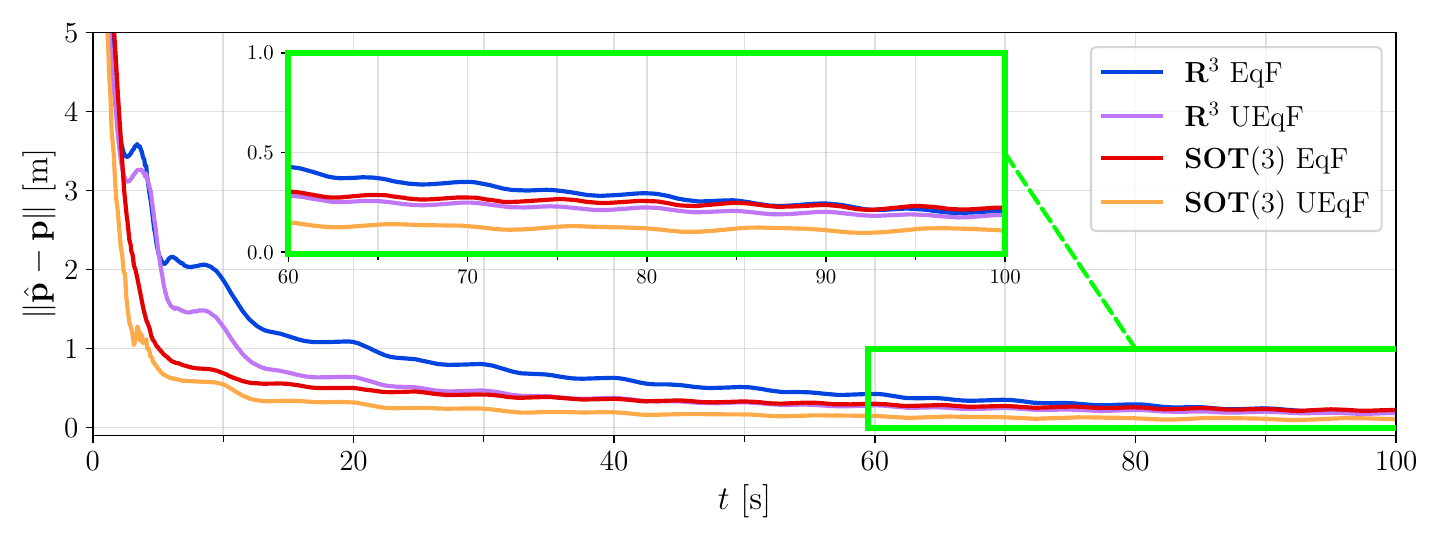}}\\
    \subfloat[ANEES distribution around $\SI{10}{\second}$, $\SI{50}{\second}$, and $\SI{90}{\second}$. \label{fig:eval_meas_noise_m2_nees}]{\includegraphics[width=\linewidth]{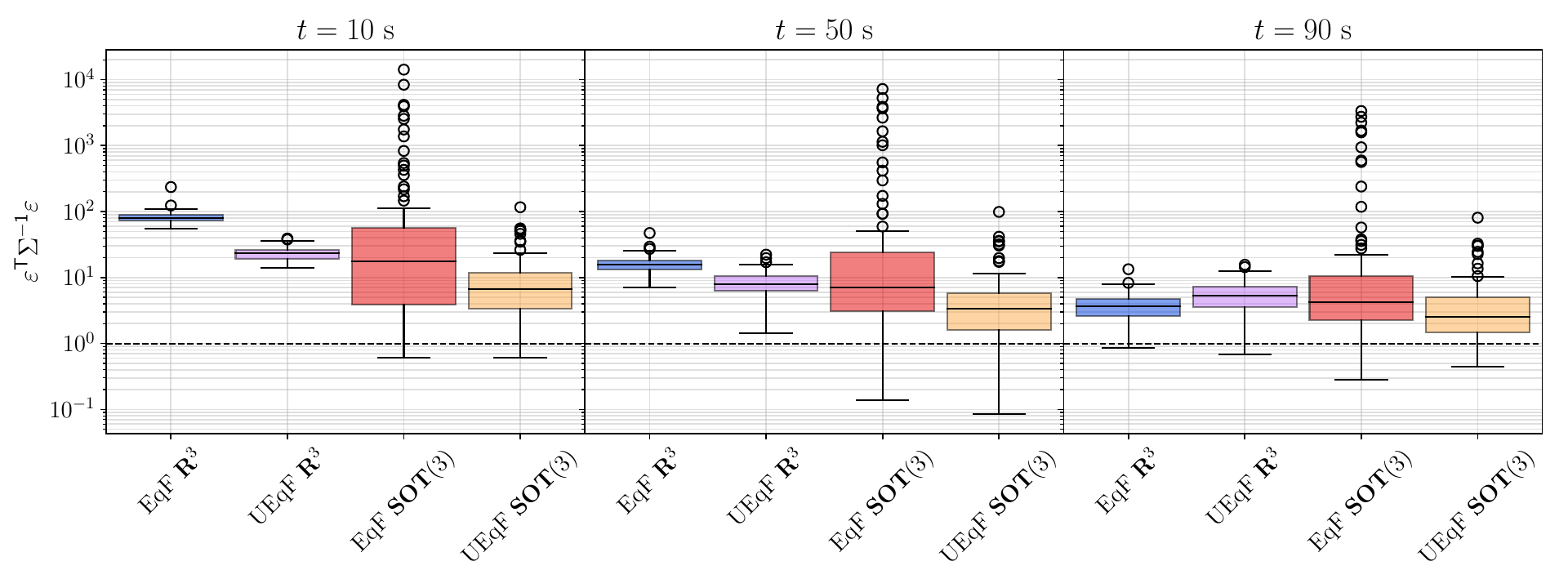}}
    \caption{Measurement-dominated noise system, with $\sigma_{\upsilon} = \SI{1}{\meter}$ and input noise standard deviation $100\times$ smaller. In measurement-dominated noise systems, filters designed using the update symmetry ($\SOT{3}$) perform better than filters designed using the propagation symmetry $\RGN{3}$.}
    \label{fig:eval_meas_noise_m2}
\end{figure}

\begin{figure}[t]
    \centering
    \subfloat[Mean Absolute Position Error \label{fig:eval_meas_noise_m1_ape}]{\includegraphics[width=\linewidth]{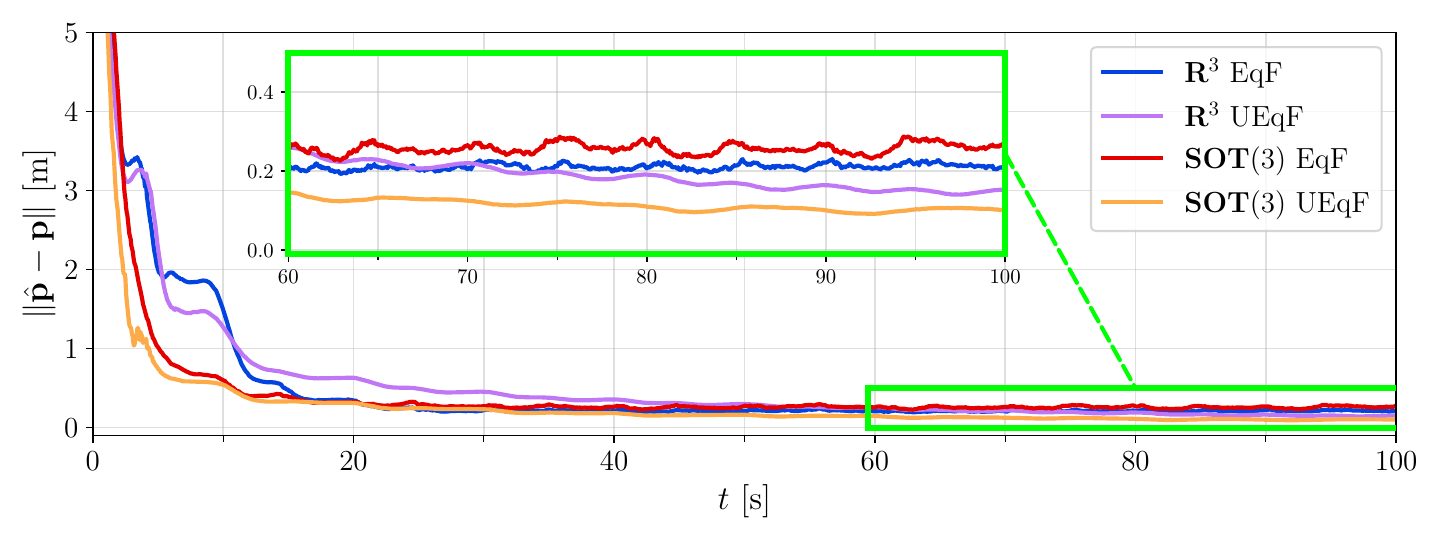}}\\
    \subfloat[ANEES distribution around $\SI{10}{\second}$, $\SI{50}{\second}$, and $\SI{90}{\second}$. \label{fig:eval_meas_noise_m1_nees}]{\includegraphics[width=\linewidth]{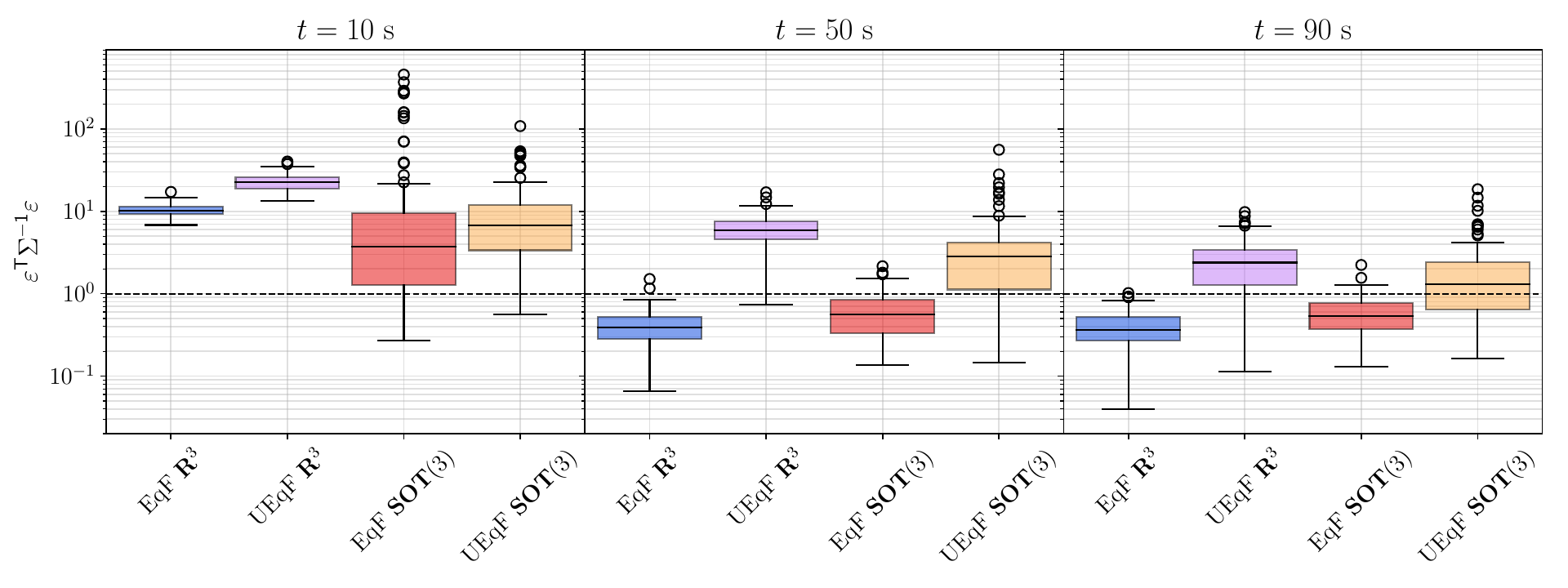}}
    \caption{Measurement-dominated noise system with only $10\times$ higher measurement noise, i.e. $\sigma_{\upsilon} = \SI{1}{\meter}$ and $\sigma_{\eta} = \SI{0.1}{\meter\per\second}$ per axis. The $\SOT{3}$-UEqF performs best, both in error and consistency, with the $\RGN{3}$-UEqF performing similarly in consistency but experiencing a slower convergence. The EqFs tend to be under-confident, though the $\SOT{3}$-EqF has the better error-performance due to the choice of symmetry, where the update is linear.
    }
    \label{fig:eval_meas_noise_m1}
\end{figure}

\subsection{Measurement-dominated Noise}
\label{sec:eval_meas_noise}

In robotic platforms, it is most common for the propagation sensor (\acsp{imu}, wheel odometry) to have lower noise than the update sensors. Therefore, we start by selecting a relatively large measurement noise level with $\sigma_{\upsilon} = \SI{1}{\meter}$ and input noise $100\times$ lower, i.e. $\sigma_{\eta}=\SI{1}{\centi\meter\per\second}$ per axis.
In \figref{eval_meas_noise_m2} we observe that the $\SOT{3}$-based filters initially converge faster and are throughout more consistent than their $\RGN{3}$ counterparts. This aligns with our theory that the choice of update symmetry is of higher importance, given the higher noise distribution in the range measurement. We also note that the UEqF in $\RGN{3}$ can handle the non-linear measurement better, as is expected with the unscented transform. Yet in the asymptotic phase of the filter at $t=\SI{90}{\second}$, the consistency differences are negligible.

We additionally performed a study with higher input noise of $\sigma_{\eta}=\SI{10}{\centi\meter\per\second}$ in \figref{eval_meas_noise_m1}. The $\SOT{3}$-UEqF is still the best realisation of all filters, as its choice of coordinates combined with the Sigma-points-based update allows for a better modelling of the underlying error and noise distribution in the filter, as its update is linear in range and thus the noise is Gaussian.

\subsection{Input-dominated Noise}
\label{sec:eval_input_noise}

\begin{figure}[t]
    \centering
    \subfloat[Average Absolute Position Error \label{fig:eval_input_noise_m2_ape}]{\includegraphics[width=\linewidth]{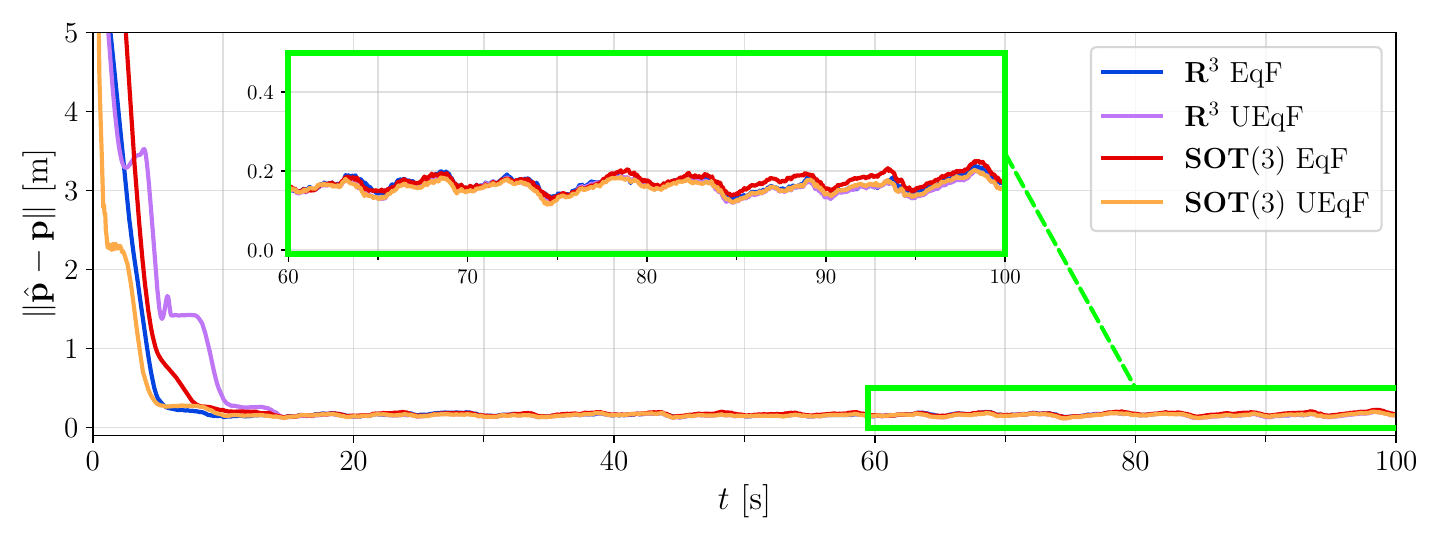}}\\
    \subfloat[ANEES distribution \label{fig:eval_input_noise_m2_nees}]{\includegraphics[width=\linewidth]{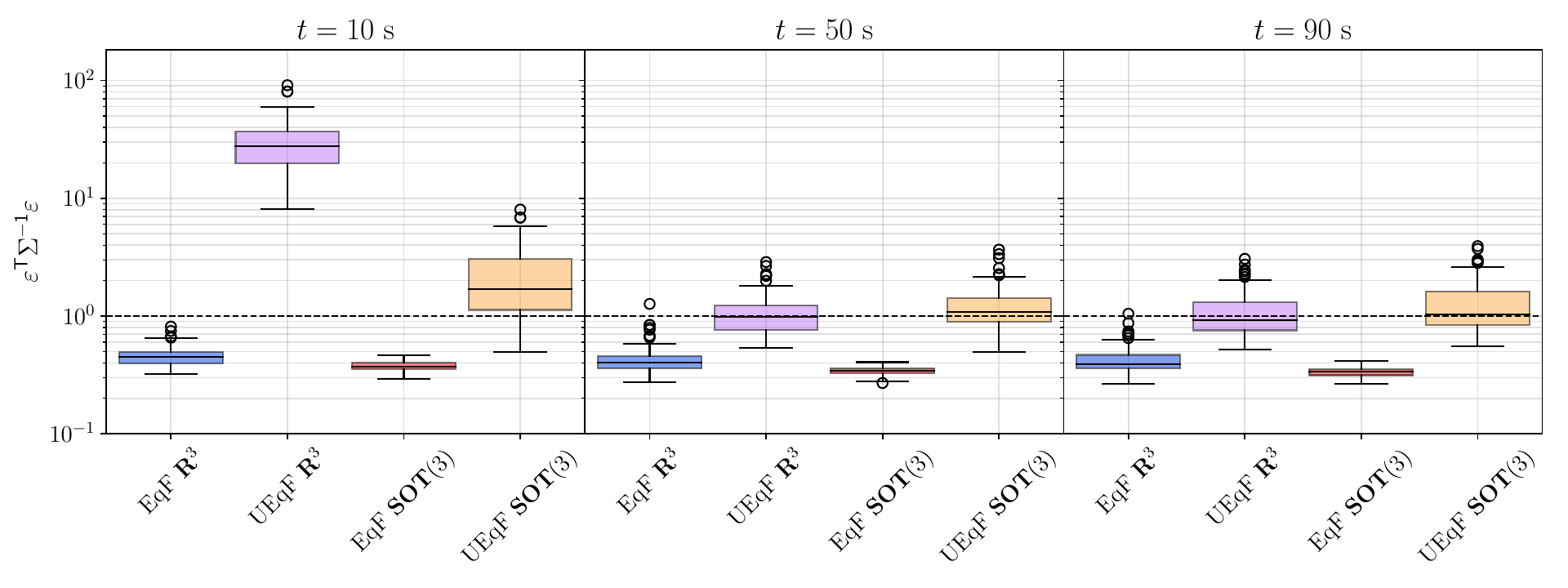}}
    \caption{Input-dominated noise systems with $\sigma_{\eta} = \SI{1}{\meter\per\second}$ and $\sigma_{\upsilon} = \SI{1}{\centi\meter}$ lead to fast convergence of all filters. All filters converge fast, with the UEqF realisations providing consistent estimates once converged. Although the initial errors are larger for the $\RGN{3}$-UEqF, it does perform best for such an input-dominated system. Interestingly, the $\SOT{3}$-UEqF is providing similar performance, while the EqFs tend to be under-confident in such a scenario.}
    \label{fig:eval_input_noise_m2}
\end{figure}

While systems with input-dominated behaviour are rare, we evaluate such a scenario for completeness. For this scenario, we expected systems with $\RGN{3}$ symmetry to perform better as the dynamics are linear. In the case of $100\times$ higher input noise, \figref{eval_input_noise_m2} shows fast state convergence for all filter realisations and equal asymptotic error behaviour due to the negligible measurement noise. However, the EqFs tend to be underconfident, whereas the UEqFs improve consistency after convergence.

\begin{figure}[t]
    \centering
    \subfloat[Average Absolute Position Error \label{fig:eval_input_noise_m1_ape}]{\includegraphics[width=\linewidth]{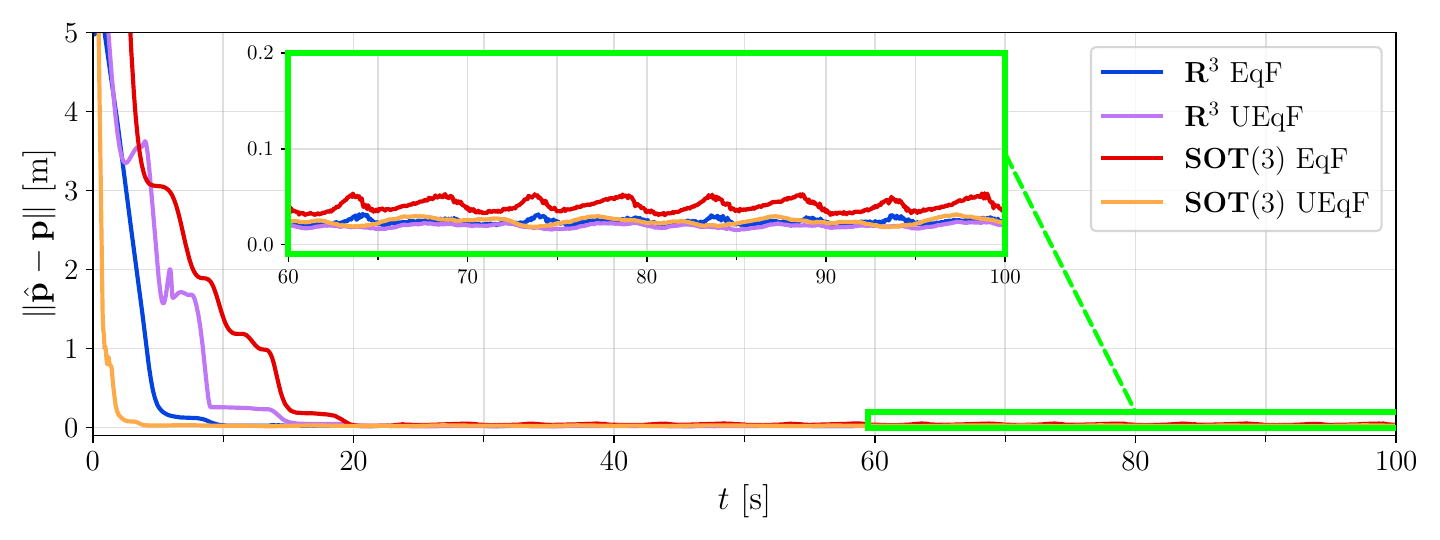}}\\
    \subfloat[ANEES distribution \label{fig:eval_input_noise_m1_nees}]{\includegraphics[width=\linewidth]{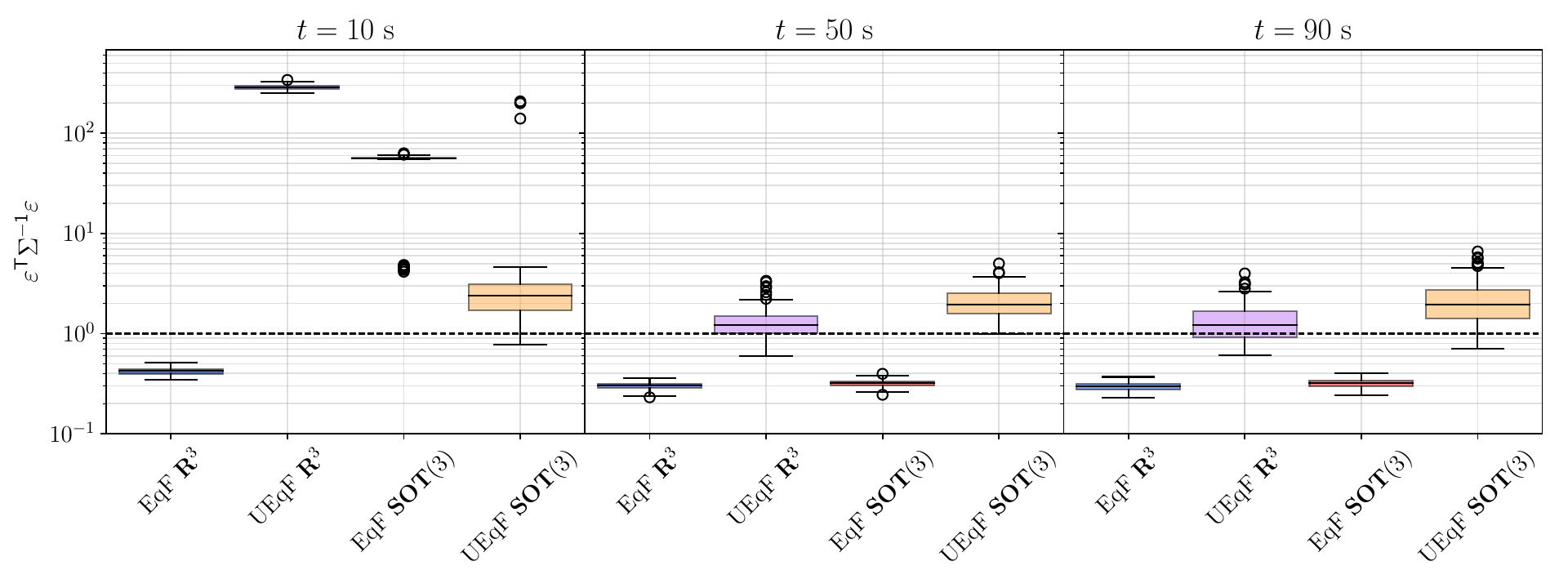}}
    \caption{Input-dominated with increased measurement noise of $\sigma_{\upsilon} = \SI{10}{\centi\meter}$ compared to $\sigma_{\eta} = \SI{1}{\meter\per\second}$. The effect of the increased measurement noise is significant in the convergence phase and duration, but negligible in the asymptotic phase, where it is similar to \figref{eval_input_noise_m2}. Yet again, the two UEqFs are more consistent once converged.}
    \label{fig:eval_input_noise_m1}
\end{figure}

Similar results are observed when increasing the measurement noise by a factor of 10, with the UEqFs performing best in \figref{eval_input_noise_m1}. The EqFs suffer similar issues with under-confident estimates and even slower convergence rates, especially for the unsuited $\SOT{3}$-symmetry.

\subsection{Equal Noise Levels}
\label{sec:eval_equal_noise}

We also analyse the filters given equal high noise levels of $\sigma_{\upsilon} = \SI{1}{\meter}$ and $\sigma_{\eta} = \SI{1}{\meter\per\second}$. We select these large values over smaller ones to amplify the estimation issues, as choosing smaller noise values can yield negligible error-plots. In this scenario, again, the UEqFs present significant advantages due to the handling of process and measurement noise. The EqFs suffer from the single symmetry choice, yielding large errors in either the propagation or the update step.

Furthermore, the $\SOT{3}$-UEqF is again the best-performing filter type. Together with the previous results, where this filter performed among the best realisations, we conclude that the update symmetry has the biggest impact on estimation performance, especially for non-Gaussian noise characteristics.

\begin{figure}[t]
    \centering
    \subfloat[Average Absolute Position Error \label{fig:eval_meas_noise_ape}]{\includegraphics[width=\linewidth]{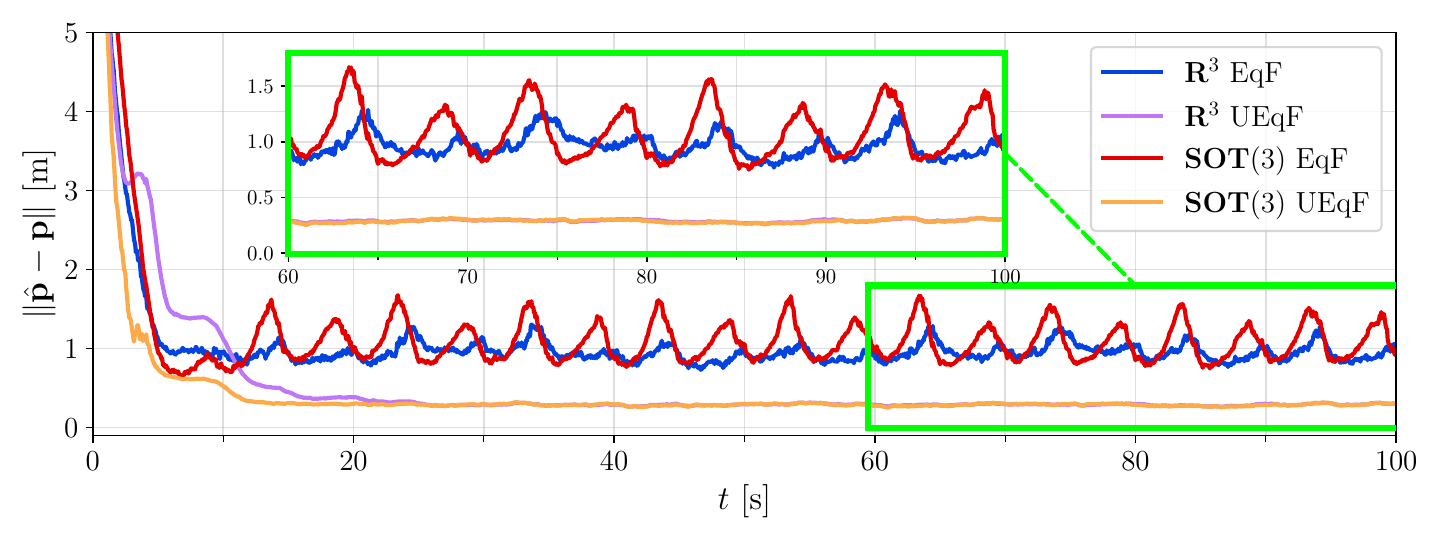}}\\
    \subfloat[ANEES distribution \label{fig:eval_meas_noise_nees}]{\includegraphics[width=\linewidth]{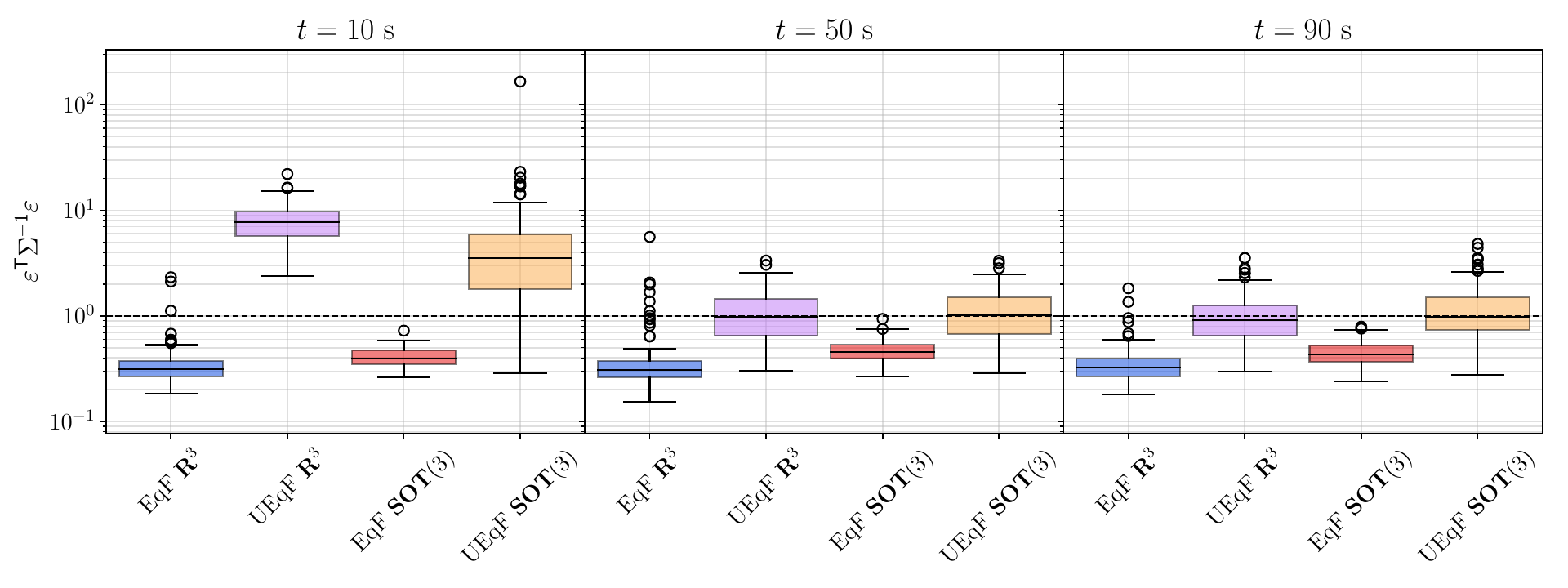}}
    \caption{With equal high noise levels of $\sigma_{\upsilon} = \SI{1}{\meter}$ and $\sigma_{\eta} = \SI{1}{\meter\per\second}$ we clearly observe the advantages of unscented filtering, both in consistency and absolute position error. Once again, it shows that the update coordinates $\SOT{3}$ present a slightly faster convergence phase and better consistency throughout. The EqFs struggle in such scenarios, as neither of the two symmetries can handle both phases (update and propagation) well, while the UEqFs can deal with non-Gaussian update or propagation noise distributions due to the unscented transform.}
    \label{fig:eval_equal_noise}
\end{figure}

\section{Discussion}
\label{sec:discussion}

With this work, we generalised unscented filtering using equivariant theory on symmetry groups. We further analysed the impact of the choice of any given symmetry group, especially when designing filter problems with non-linear dynamics or measurement functions.

\subsection{Symmetry Choice}
While the presented  UEqF algorithm in spherical coordinates has been shown to be superior to the other filters, we further conclude the following two things: First, the UEqFs can handle the non-linearities of either noise better, and show similar consistency performance throughout all evaluations, especially the $\SOT{3}$-UEqF. Secondly, in measurement-dominated systems, filters designed with the update symmetry perform significantly better, while the difference is smaller in input-dominated systems.

Thus, we conclude that the choice of update symmetry is more important when designing filters for non-Gaussian distributions, since the fusion of estimates and uncertainty is performed in these coordinates during the update step. Hence, better linearisation of the output can significantly impact information diffusion. Also, the UEqF shows less sensitivity to input and measurement noise, underscoring the need for unscented transforms in systems with non-Gaussian distributions.

\subsection{Computational Complexity}
Between the EqF and UEqF algorithms, the main difference lies in how the covariance estimate is computed. The EqF performs a single operation to compute the propagated and updated covariance matrices of a given dimension. Given that local coordinates require the calculation of a matrix exponential \eqref{equ:ueqf_prop_err_mean}, this yields longer computation times for the UEqF algorithms.

\tabref{filter_timings} shows a comparison of the average runtime of each algorithm using Python on a standard desktop PC, without any computationally efficient programming for the matrix calculations. Given the trajectory length of \SI{100}{\second}, all algorithms can run faster than real-time, with the $\RGN{3}$ EqF taking on average $\SI{2.49}{\second}$. However, as is well known, the UEqF is computationally more complex and requires up to 16 times as long as the $\RGN{3}$ EqF. The major impact of this longer duration comes from the time required to perform the propagation step.

\begin{table}[htbp]
\centering
\caption{Comparative filter timings for function calls (P for propagation and U for update) and averaged total run time}
\label{tab:filter_timings}
\begin{tabular}{l l S[table-format=1.4] S[table-format=1.4] S[table-format=2.1]}
\toprule
\textbf{Filter} &  & {\textbf{Mean [ms]}} & {\textbf{Std. [ms]}} & {\textbf{Total/run ratio}} \\
\midrule
\multirow{2}{*}{$\RGN{3}$ EqF}
    & P   & 0.0978 & 0.0225 & {\multirow{2}{*}{1.0}}  \\
    & U  & 0.0941 & 0.0190 &                          \\
\midrule
\multirow{2}{*}{$\SOT{3}$ EqF}
    & P   & 0.2321 & 0.0559 & {\multirow{2}{*}{2.3}}  \\
    & U  & 0.2427 & 0.0592 &                          \\
\midrule
\multirow{2}{*}{$\RGN{3}$ UEqF}
    & P   & 0.3309 & 0.0123 & {\multirow{2}{*}{2.9}}  \\
    & U  & 0.2186 & 0.0082 &                          \\
\midrule
\multirow{2}{*}{$\SOT{3}$ UEqF}
    & P   & 1.8791 & 0.0464 & {\multirow{2}{*}{15.7}} \\
    & U  & 0.5382 & 0.0132 &                          \\
\bottomrule
\end{tabular}
\end{table}

\section{Conclusion}
These insights yield direct advantages for robotic applications where sensors with non-linear Cartesian measurements are used.
An example is the equivariant Range-SLAM~\cite{ge_equivariant_2025}, where range measurements are fused with a $\SE[2]{3}$ INS symmetry coupled with $\SOT{3}$ anchor states. Given the results above, in this scenario, we argue that choosing the UEqF over the static EqF will improve estimation performance. Further, given common noise characteristics of range sensors and \acp{imu} (measurement-dominated), a switch to an $\SOT{3}$-based INS symmetry could yield even better results.

\section*{GenAI Usage}
Grammarly~\cite{grammarly} has been used to improve the grammar and structure of this paper. Codex~\cite{codex} and Claude~\cite{claude} were used to enhance the Python code for plotting and the LaTeX code of this document in line with the \emph{IEEE CSS GenAI Guidelines.}\footnote{\href{https://ieeecss.org/sites/ieeecss/files/2024-01/GenAI-Statement-final.docx}{GenAI-Statement-final.docx} (Accessed Mar. 31, 2026).} 
No GenAI tools were used to produce any text, data, or algorithmic code.

\bibliographystyle{styles/ieee/IEEEtran}
\bibliography{refs/zotero_scm_autoupdate_papers, refs/genai_tools}

\end{document}